\documentclass[english,submission]{programming}
\usepackage[backend=biber]{biblatex}
\usepackage{multicol}
\usepackage{tikz}
\usetikzlibrary{arrows.meta}
\usepackage{pgfplots}
\pgfplotsset{compat=1.18}
\definecolor{OxfordBlue}{rgb}{0.0, 0.20, 0.42}% Oxford Blue (#002147), brightened for legibility: #00336B
\usepackage{ccicons}
\usepackage{tabularx}
\newcolumntype{R}{>{\raggedleft\arraybackslash}X}
\newcolumntype{L}{>{\raggedright\arraybackslash}X}

\paperdetails{
  perspective=engineering,
  area={General-purpose programming, Modularity and separation of concerns, Memory management, Agent-based modeling},
  license=cc-by,
}
\makeatletter
\patchcmd{\endabstract}{{\microtypesetup{activate=false}\Large\selectfont \P@banner\par}}{}{}{\PackageWarning{arXiv}{banner patch failed}}
\patchcmd{\endabstract}{{\color{P@Blue}\rule{\linewidth}{.5\P@corebaselineskip}\par}}{}{}{\PackageWarning{arXiv}{rule patch failed}}
\boolfalse{P@submission}
\defpagestyle{P@titlepage}{{}{}{}}{%
{}{%
  \begin{minipage}[b][0pt][b]{\textwidth}
    \null\noindent\normalfont\hspace{-1mm}\P@lic@Image\hfill
    \begin{minipage}[b]{\dimexpr\linewidth - \P@lic@imagewidth - 1\columnsep\relax}%
      \scriptsize\textcopyright\ {\@authorrunning}\\
      \P@lic@Text
    \end{minipage}%
  \end{minipage}
}{}
}
\makeatother
\begin{document}

\title{Separating Active State from Historical Output: Memory-Aware Programming Patterns for Agent-Based Economic Models}
%\subtitle{Preparing Articles for Programming}% optional
\titlerunning{Separating Active State from Historical Output} %optional, in case that the title is too long; the running title should fit into the top page column

\author{Soheyla Tofighi}
%\authorinfo{is the author of this {LaTeX} class. Contact him at
%  \email{tobias.pape@hpi.uni-potsdam.de}.}
\author{Patrik Christen}[orcid.org/0000-0001-8854-0682]
\affiliation{Institute for Information Systems, FHNW, Switzerland}
%\authorinfo{is associate editor for the first two issues of The Art, Science,
%  and Engineering of Programming. Contact her at \email{lopes@ics.uci.edu}.}
%\affiliation{University of California, Irvine, USA}
%\author[a]{Robert Hirschfeld}[https://orcid.org/0000-0002-4249-6003]
%\authorinfo{is chair of the AOSA steering committee. The Art, Science,
%  and Engineering of Programming is published by AOSA. Contact Robert at %\email{hirschfeld@hpi.uni-potsdam.de}.}

% \authorrunning{T. Pape, C. Lopes, R. Hirschfeld} % Optional, for long author lists

 % please provide 1--5 keywords

%%%%%%%%%%%%%%%%%%%%%%%%%%%%%
% Please go to https://dl.acm.org/ccs/ccs.cfm and generate your Classification
% System [view CCS TeX Code] stanz and copy _all of it_ to this place.
%% From HERE


% To HERE
%%%%%%%%%%%%%%%%%%%%%%%

\maketitle

% Please always include the abstract.
% The abstract MUST be written according to the directives stated in 
% http://programming-journal.org/submission/
% Failure to adhere to the abstract directives may result in the paper
% being returned to the authors.

%=============================================================
%% arXiv formatting
%\documentclass[11pt,a4paper]{article}
%\usepackage[utf8]{inputenc}
%\usepackage[T1]{fontenc}
%\usepackage[margin=1in]{geometry}
%\usepackage{amsmath,amssymb}
%\usepackage{booktabs}
%\usepackage{tabularx}
%\usepackage{listings}
%\usepackage{hyperref}
%\usepackage[backend=biber,style=numeric]{biblatex}
%\addbibresource{bibliography.bib}
%
%\newcolumntype{R}{>{\raggedleft\arraybackslash}X}
%\newcolumntype{L}{>{\raggedright\arraybackslash}X}
%\lstset{basicstyle=\ttfamily\small, breaklines=true}
%
%\title{Separating Active State from Historical Output: Memory-Aware Programming Patterns for Agent-Based Economic Models}
%\author{
%  Soheyla Tofighi and Patrik Christen\\
%  \small Institute for Information Systems, FHNW, Switzerland
%}
%\date{13 December 2026}
%
%\begin{document}
%\maketitle
%=============================================================

\begin{abstract}
\noindent\textbf{Context:} Large-scale agent-based economic models store evolving population states and extensive historical output, where retaining and repeatedly processing full trajectories increases runtime and memory requirements during long simulations.\\
\textbf{Inquiry:} How can memory-aware programming strategies reduce active memory consumption and runtime in array-based economic simulations while preserving the historical information required for computation and post-hoc analysis?\\
\textbf{Approach:} Informed by static inspection of the INET Oxford macromodel, we built a standalone prototype reproducing its data structures and access patterns, and conducted controlled comparisons across four strategies: selective historical access, bounded rolling histories, incremental archival, and compact numeric representations.\\
\textbf{Knowledge:} Bounding active histories to computational dependencies yields the largest combined gains, while separating active state from external incremental archival preserves full analytical trajectories at controlled storage and reconstruction trade-offs, and field-specific mixed precision halves remaining array footprints with trajectory deviations within the chosen tolerances.\\
\textbf{Grounding:} Across ten repetitions per scenario at 240 simulated months, selective access reduced logically required historical payload by 99.17\% and median runtime by 18.94\%; bounded rolling histories reduced retained history payload by 98.86\% (from 122.27~MiB to 1.396~MiB) and achieved a $9.33 \times$ speedup over the baseline without archival; and mixed precision reduced retained array payload by 48.59\% and peak resident-memory increase by 34.89\%, with a maximum relative L2 deviation of $5.41 \times 10^{-6}$ over the full trajectory.\\
\textbf{Importance:} Matching state retention to computational dependencies and decoupling active execution state from analytical archival substantially lowers memory bottlenecks in agent-based simulations. The resulting design patterns, validated in a controlled prototype, are directly applicable to production economic models and inform future data-oriented simulation architectures.
\end{abstract}

\section{Introduction}

Agent-based models (ABMs) represent economic systems through interacting entities, such as individuals, households, firms, and banks, whose behavioural rules and interactions generate aggregate outcomes~\cite{Axtell2025}. Large populations, multidimensional relationships, and historical state create substantial computational demands. Repeated runs for calibration, uncertainty analysis, and scenario comparison further increase these demands, making simulation performance important for both model scale and research throughput~\cite{Breitwieser2023, Breitwieser2024, Platt2020, Kang2022}.

Memory access can constrain performance even when substantial computational capacity is available. Poor locality and unnecessary data movement increase processing overhead, particularly in memory-bound applications~\cite{Breitwieser2023, Drepper2007}. Software design can address these costs by controlling how much data is accessed, moved, and retained before pursuing detailed physical-layout optimisations~\cite{Drepper2007}. This article uses the term \emph{memory-aware programming} to describe these decisions, including historical access, retention policies, separation of active state from archival output, and numeric representation.

The investigation draws on the open-source macromodel maintained by the Institute for New Economic Thinking (INET) at the Oxford Martin School, University of Oxford, hereafter the INET Oxford macromodel~\cite{INETComplexity2026,Wiese2024,Poledna2023}. Its implementation stores population-level data in NumPy arrays and retains time-dependent values across simulation periods. Static inspection identified growing historical storage and calculations that reconstruct complete histories despite requiring only selected periods. Building on these observations, we ask how memory-aware programming strategies can reduce runtime and memory consumption in large-scale agent-based economic models.

Four strategies are evaluated in a standalone prototype derived from the INET Oxford macromodel. The prototype reproduces the model's relevant data structures and access patterns while simplifying its economic behaviour. Selective historical access retrieves required periods without reconstructing complete histories. Bounded rolling histories retain only the periods needed for future calculations~\cite{Datar2002}. Incremental archival preserves historical output outside active model memory~\cite{Ferreira2014, Ibtesham2015, Li2014}. Compact numeric representations reduce storage where value ranges and precision requirements permit~\cite{Harris2020, Higham2022, Vana2017}.

The evaluation examines trade-offs between runtime, active memory, persistent storage, historical availability, and numerical accuracy. Its contribution is a controlled comparison of these strategies and their implications for separating computational state from analytical output. We use a simplified, self-contained prototype so that each memory-management mechanism can be studied in isolation from multi-country data dependencies. The prototype reproduces the array-based data structures and temporal access patterns identified in the production model while simplifying its economic behaviour, so the results show what the strategies can achieve in a controlled setting; their magnitude in the production model remains to be established.

\section{Background}

\subsection{Essential Concepts and Related Work}

Large agent populations and repeated state updates can make simulation performance sensitive to data representation and access. Breitwieser et al.~\cite{Breitwieser2023, Breitwieser2025} identify memory access as an important constraint in agent-based simulation workloads, particularly where relatively little computation is performed per accessed value. Modern systems mitigate memory-access costs through a hierarchy of registers, caches, and main memory, but performance remains constrained by access latency and available bandwidth~\cite{Wulf1995, Drepper2007}.

Memory-efficient programming can address these constraints by reducing unnecessary copying, limiting retained data, and selecting suitable numeric representations. Avoiding unnecessary copies is an established optimisation for numerical computation with NumPy~\cite{VanDerWalt2011}. For calculations with bounded temporal dependencies, sliding-window processing provides a related principle: computations retain a limited recent window rather than the complete sequence of observations~\cite{Datar2002}.

Historical output introduces a separate storage requirement. Checkpointing research examines incremental representations that reduce the amount of state written to persistent storage~\cite{Ferreira2014}, compression that trades storage savings against processing overhead~\cite{Ibtesham2015}, periodic full-state checkpoints that limit reconstruction costs~\cite{Li2014}, and prediction-based compression of floating-point data, in part using XOR residuals \cite{Ratanaworabhan2006,Lindstrom2006}. These approaches inform the archival strategies investigated here, whose purpose is to preserve simulation output for subsequent analysis.

Numeric representation provides another opportunity to reduce memory requirements. NumPy arrays store elements using a common data type, so changing an array from a 64-bit to a 32-bit representation halves its element payload when its dimensions remain unchanged~\cite{Harris2020}. Integer compaction must preserve the required value range, while floating-point compaction also reduces precision and can introduce errors that propagate through successive simulation steps~\cite{Higham2022}. Reduced-precision work in numerical weather prediction illustrates the importance of evaluating accuracy over complete model runs~\cite{Vana2017}. These considerations motivate field-specific type selection and trajectory-level validation. Similarly, modern systems languages have standardised narrow floating-point formats (such as \texttt{std::float16\_t} and \texttt{std::bfloat16\_t} in ISO C++23~\cite{Olsen2022P1467R9}) to exploit hardware support for reduced-precision numeric representations.

\subsection{INET Oxford Macromodel and Baseline Memory Structure}

The INET Oxford macromodel is an open-source framework (released under the Apache-2.0 licence) implemented in Python and uses NumPy arrays for population-level data and numerical operations. The following observations derive from static inspection of commit \texttt{76ac000} of the INET Oxford macromodel repository~\cite{INETComplexity2026,Wiese2024,Poledna2023}. They identify potential optimisation opportunities whose performance effects require experimental evaluation.

Within each country, population containers represent individuals, households, and firms, with each attribute stored across agents in a separate contiguous array, i.e., a structure-of-arrays layout that supports vectorised calculations \cite{Strzodka2012,Christen2027WCCS}. Numeric identifiers encode relationships between populations, including individual-to-household and individual-to-firm assignments. The common \texttt{Agent} base class stores state variables in a dictionary and retains an initial copy for resetting the simulation.

Time-dependent variables are managed by the \texttt{TimeSeries} class. Each field maps to a Python list containing its initial value and subsequently appended timestep values. Entries may be scalars, population vectors, or agent-by-industry matrices. The interface provides access to the initial, current, previous, and complete historical values through \texttt{initial()}, \texttt{current()}, \texttt{prev()}, and \texttt{historic()}, respectively. When only one entry exists, \texttt{prev()} returns that entry.

Although matrix histories conceptually have three dimensions ($\text{timesteps} \times \text{entities} \times \text{industries}$), each timestep is stored as a separate array within a Python list. For a fixed data type, the retained array payload therefore grows in proportion to these three dimensions. The baseline retains all values until reset or destruction, regardless of how much history each field requires for future calculations.

Historical access requirements vary. Some calculations use only current or previous values, wage-related calculations process bounded recent windows, and delayed capital availability requires selected earlier purchases. Other operations convert complete historical lists into NumPy arrays before selecting or processing the required values. Repeating these conversions as histories grow can increase temporary allocation and copying even when the calculation uses only a small subset of the stored periods.

The model also writes historical results to files in Hierarchical Data Format version 5 (HDF5) by converting histories already accumulated in memory. Computational history and archival output consequently share the same in-memory storage. Values can remain retained for later analysis after they cease to be required by active calculations.

Finally, the implementation contains continuous numerical fields alongside identifiers, categories, Boolean indicators, and bounded integers. Their different requirements motivate an audit of numeric representations. Static inspection alone cannot establish which narrower types preserve the necessary range and precision.

These observations motivate the four experimental strategies: selective historical access, dependency-based retention, incremental archival, and field-specific numeric compaction.

\section{Experimental Design}

\subsection{Standalone Prototype}

The standalone prototype provides a controlled testbed that isolates the memory-management strategies from multi-country data dependencies. It reproduces the core data structures and temporal access patterns identified in the full model and a simplified macroeconomic feedback loop, but not the model's complete economic behaviour.

The prototype includes country-level containers for households, firms, and individuals, with population attributes stored primarily in NumPy arrays. Household-by-industry and firm-by-industry matrices represent multidimensional relationships. Monthly updates generate simulation state values that the baseline retains as complete histories. Calculations use recent-history windows, selected delayed periods, and repeated reconstruction of historical arrays.

Individuals are assigned to households and firms. Firm wages flow through individuals into household income, which determines consumption and subsequent demand for firms. Firms respond through production and capital updates. This simplified feedback loop provides evolving simulation states while preserving the memory-access patterns targeted by the experiments.

\subsection{Shared Experimental Set-Up and Validation}

All implementations receive identical initial conditions and monthly inputs generated from a fixed random seed. Separate random-number streams for input categories and simulation periods make inputs independent of implementation execution order. Each experimental variant changes the targeted component while preserving the model equations, agent assignments, and simulation sequence.

The experiments use the common configuration in Table~\ref{tab:config}. Experiments~1 and~2 vary simulation duration. Experiment~3 additionally varies archival strategy and checkpoint interval, while Experiment~4 compares numeric representations over 240~months.
\begin{table}[htbp]
\centering
\small
\setlength{\tabcolsep}{4pt}
\caption{Common prototype and benchmark configuration.}
\label{tab:config}
\begin{tabularx}{\textwidth}{Ll}
\toprule
\textbf{Parameter} & \textbf{Value} \\
\midrule
Households & 2,000 \\
Individuals & 4,000 \\
Firms & 500 \\
Industries & 10 \\
Simulation durations for Experiments 1--3 & 12, 24, 60, 120, 240 months \\
Simulation duration for Experiment 4 & 240 months \\
Consumption window & 3 months \\
Wage-markup window & 6 months \\
Reservation-wage window & 6 months \\
Unemployment benefit & 1,200 \\
Random seed & 42 \\
Repetitions per implementation and duration & 10 \\
\bottomrule
\end{tabularx}
\end{table}

Correctness is evaluated before interpreting performance. Validation compares relevant arrays throughout the tested trajectory and deterministic aggregate outputs at completion. Comparisons require exact numerical equality (\texttt{numpy.testing.assert\_array\_equal} or zero-tolerance comparisons) or agreement within specified relative and absolute numerical tolerances (\texttt{numpy.testing.assert\_allclose} or \texttt{numpy.allclose}), depending on the experimental configuration. A variant is accepted only if it preserves the tested behaviour within these criteria.

Saved benchmark metadata records Windows~11, Python~3.12.10, NumPy~2.5.1, 14 physical CPU cores, 20 logical processors, and approximately 16~GiB of system memory.

Runtime and memory are measured in separate runs. Runtime measurements exclude memory instrumentation. Memory runs sample process resident memory using \texttt{psutil} at 1~ms intervals. The reference measurement is taken after garbage collection and before model creation. Each implementation runs in a fresh Python process to avoid carrying retained objects and allocator state between implementations. Unless otherwise specified, implementation order alternates between repetitions. Medians summarise measurements, and first and third quartiles describe variability.

The principal runtime metric is wall-clock simulation-loop time, excluding process startup and benchmark-controller execution. Experiment~3 additionally measures simulation and archival time. Memory and storage measurements distinguish the quantities in Table~\ref{tab:metrics}.
\begin{table}[htbp]
\centering
\small
\setlength{\tabcolsep}{4pt}
\caption{Measurement categories used across the experiments.}
\label{tab:metrics}
\begin{tabularx}{\textwidth}{>{\raggedright\arraybackslash}p{0.32\linewidth}L}
\toprule
\textbf{Metric} & \textbf{Interpretation} \\
\midrule
Sampled peak process-memory increase & Maximum sampled process-memory increase relative to the measurement reference point \\
Final process-memory increase & Process-memory increase at completion \\
Retained NumPy-array payload & Sum of array payloads within the stated counting scope, counting each distinct array object once \\
Logical historical materialisation & Shape-based estimate of array payload constructed or required by an operation \\
Archive size & Persistent storage used by archived output \\
\bottomrule
\end{tabularx}
\end{table}

In Experiments~1--3, retained history payload counts NumPy arrays in the active simulation state lists. Experiment~4 additionally reports total counted retained array payload, including permanent initial arrays and static state. These measures exclude Python-container overhead, allocator metadata, and temporary arrays. Process-memory measurements capture the broader resident footprint but are influenced by allocation behaviour and sampling. Logical materialisation estimates describe array payload rather than physical DRAM traffic or cache-line transfers. Percentages and ratios are calculated from unrounded measurements.

The comparisons follow a defined progression. Experiment~1 compares selective access with the original baseline. Experiment~2 adds bounded retention to selective access and compares all three implementations. Experiment~3 adds archival to the rolling-history implementation. Experiment~4 independently compares compact representations against that same rolling-history control.
\subsection{Selective Historical Access}
Experiment~1 examines whether a calculation can retrieve selected historical values without reconstructing the complete stored history. It targets the firm capital-stock update, where purchases are recorded as monthly firm-by-industry matrices. Industry-specific capital-input delays are generated as integers from 0 to 3~months and determine when purchases become available as capital.

The baseline converts the purchase history into an array with dimensions of $\text{historical periods} \times \text{firms} \times \text{industries}$ during every capital-stock update:
\begin{lstlisting}[language=Python]
complete_purchase_history = np.array(
	self.ts.historic("capital_purchases")[1:]
)
\end{lstlisting}

It then selects a delayed period for each industry. As simulation duration increases, the reconstructed array contains progressively more data that the calculation does not use. This pattern reflects the capital-stock access observed in the INET Oxford macromodel implementation.

The \texttt{SelectiveHistoryFirms} variant inherits from the baseline \texttt{Firms} class and overrides the capital-stock calculation. It selects the required monthly array directly from the existing list and copies the relevant industry column into the delayed-purchase array:
\begin{lstlisting}[language=Python]
required_period = purchase_history[-delay - 1]

delayed_purchases[:, industry] = (
	required_period[:, industry]
)
\end{lstlisting}

Both implementations retain the complete purchase history and use identical delays, capital values, inputs, and economic calculations. The change therefore targets temporary historical materialisation while preserving long-lived storage.

The benchmark varies simulation duration using Table~\ref{tab:config}. Correctness tests compare capital-stock arrays after each simulated month, and benchmark controllers compare final aggregate outputs.

A separate shape-based analysis estimates cumulative payload materialised by the baseline and historical payload logically required by selective access. Estimates use array dimensions and eight bytes per \texttt{float64} value.
\subsection{Bounded Rolling History}
Experiment~2 evaluates field-specific retention limits that bound historical storage while preserving the values required for future calculations. Older periods are removed from active histories, so this variant does not preserve a complete archive for subsequent analysis.

The baseline derives initial, current, and previous values from list positions. Removing early entries would therefore change the meaning of initial-value access. Similarly, retained list length ceases to represent elapsed simulation time once a history reaches its retention limit.

The \texttt{RollingTimeSeries} implementation addresses these requirements by maintaining permanent initial values, field-specific retention limits, bounded active histories, and absolute series lengths. Each append increments the absolute length and removes entries beyond the retention limit. Initial values remain separately accessible. The \texttt{length()} method reports the total number of values generated since initialisation, while \texttt{retained\_length()} reports the number currently retained.

A minimum of two recent values preserves current and previous-value access. Wider windows follow the dependencies of individual calculations (Table~\ref{tab:retention}).
\begin{table}[htbp]
\centering
\small
\setlength{\tabcolsep}{4pt}
\caption{Retention requirements for active histories.}
\label{tab:retention}
\begin{tabularx}{\textwidth}{lLL}
\toprule
\textbf{Population} & \textbf{Field} & \textbf{Retention requirement} \\
\midrule
Households & Income; target consumption & 2 values \\
Households & Consumption & Maximum of 2 and the consumption window \\
Firms & Capital stock; used capital; wage markup & 2 values \\
Firms & Capital purchases & Maximum capital delay plus one \\
Firms & Desired and realised labour inputs & Maximum of 2 and the wage-markup window \\
Individuals & Employee income & Maximum of 2 and the reservation-wage window \\
Individuals & Reservation wage & 2 values \\
\bottomrule
\end{tabularx}
\end{table}

Corresponding household, firm, and individual subclasses use the rolling simulation state implementation. The firm variant extends selective historical access from Experiment~1. Comparing selective and rolling history therefore isolates the additional effect of bounded retention.

The benchmark compares baseline, selective-history, and rolling-history implementations across the durations in Table~\ref{tab:config}. For trajectory validation, baseline and rolling models are advanced side by side for 36~months. After each month, relevant household, firm, and individual arrays are compared using \texttt{numpy.testing.assert\_allclose} with relative and absolute tolerances of $10^{-12}$. Retained rolling windows are also compared with the corresponding trailing portions of complete baseline histories.

\subsection{Incremental Archival}
Experiment~3 preserves historical output outside active model memory. An independent archive observer records the rolling-history model without altering its computational history. Month zero is archived before execution, followed by a snapshot after every completed month. A simulation of $n$ months therefore produces $n+1$ archived states.

Each dynamic snapshot contains the current value of every registered simulation state field for households, firms, and individuals. Static identifiers, mappings, and configuration-dependent arrays are stored once. A deterministic \texttt{SnapshotLayout} specifies field order, data types, shapes, byte offsets, and payload size. All archival strategies encode the same information.

\begin{figure}[htbp]
\centering
\begin{tikzpicture}[x=0.8cm,y=0.85cm,font=\footnotesize,
  full/.style={draw=black!70,fill=white,minimum width=0.5cm,minimum height=0.5cm,inner sep=0pt},
  comp/.style={draw=OxfordBlue,fill=OxfordBlue!25,minimum width=0.38cm,minimum height=0.38cm,inner sep=0pt},
  delta/.style={draw=OxfordBlue,fill=OxfordBlue!60,minimum width=0.22cm,minimum height=0.22cm,inner sep=0pt},
  dep/.style={-{Stealth[length=3pt]},draw=black!55,thin}]
  % month axis
  \node[anchor=east,font=\scriptsize,text=black!70] at (-0.6,0.55) {Month};
  \foreach \m in {0,...,8} { \node[font=\scriptsize,text=black!70] at (\m,0.55) {\m}; }
  % row labels
  \node[anchor=east] at (-0.6,0)    {No archive};
  \node[anchor=east] at (-0.6,-0.9) {Raw snapshots};
  \node[anchor=east] at (-0.6,-1.8) {Compressed snapshots};
  \node[anchor=east] at (-0.6,-2.7) {Compressed XOR deltas};
  \node[anchor=east,align=right] at (-0.6,-3.6) {Checkpointed\\compressed XOR deltas};
  % no archive
  \draw[dashed,black!40] (-0.3,0) -- (8.3,0);
  \node[fill=white,font=\scriptsize,text=black!60] at (4,0) {no persistent output (control)};
  % raw and compressed snapshots
  \foreach \m in {0,...,8} { \node[full] at (\m,-0.9) {}; \node[comp] at (\m,-1.8) {}; }
  % compressed XOR deltas
  \node[comp] at (0,-2.7) {};
  \foreach \m [evaluate=\m as \p using int(\m-1)] in {1,...,8} {
    \node[delta] at (\m,-2.7) {};
    \draw[dep] (\p+0.27,-2.7) -- (\m-0.17,-2.7);
  }
  % checkpointed compressed XOR deltas (interval 4 for illustration)
  \foreach \m in {0,...,8} {
    \pgfmathtruncatemacro{\r}{mod(\m,4)}
    \ifnum\r=0 \node[comp] at (\m,-3.6) {}; \else \node[delta] at (\m,-3.6) {}; \fi
  }
  \foreach \m [evaluate=\m as \p using int(\m-1)] in {1,2,3,5,6,7} {
    \draw[dep] (\p+0.27,-3.6) -- (\m-0.17,-3.6);
  }
  % legend
  \node at (3,-4.6) {%
    \tikz[baseline=-0.6ex]\node[full,minimum width=0.3cm,minimum height=0.3cm]{};\ raw snapshot\qquad
    \tikz[baseline=-0.6ex]\node[comp,minimum width=0.3cm,minimum height=0.3cm]{};\ compressed snapshot\qquad
    \tikz[baseline=-0.6ex]\node[delta]{};\ compressed XOR delta};
\end{tikzpicture}
\caption{Archival strategies, shown for months 0--8. Each column is one archived state after a completed month; each snapshot is complete, and box size indicates relative storage. Arrows show that a delta encodes the bitwise XOR difference to the preceding raw payload, so a state is reconstructed from the nearest complete snapshot onwards. Checkpoints are drawn every four months for illustration; the principal benchmark uses 12~months. Static state is stored once in all cases.}
\label{fig:archival_cases}
\end{figure}
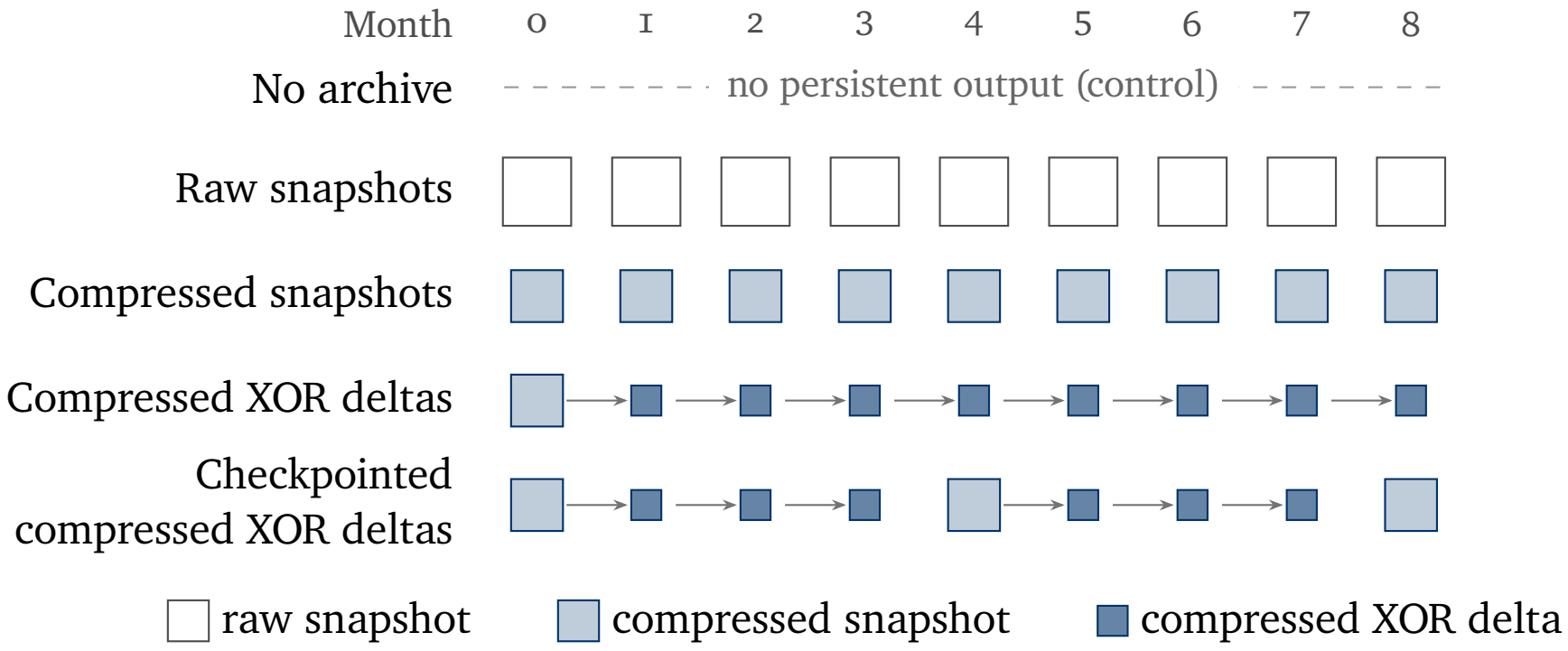

Five benchmark cases compare storage and reconstruction approaches (Figure~\ref{fig:archival_cases}).

Bitwise XOR permits exact byte-level reconstruction of integer and floating-point arrays. Periodic complete snapshots provide reconstruction anchors for historical access.

The archive consists of a JSON manifest, one static-state payload, and one binary file per archived state. Entries are written immediately. Delta strategies retain one preceding raw payload to construct the next delta.

All strategies use the rolling-history configuration in Table~\ref{tab:config}. Compression uses \texttt{zlib} at level~6, and the principal checkpoint interval is 12~months. Each duration--strategy combination is measured ten times in a fresh process, with strategy order rotated between repetitions.

Measurements include model-step time, simulation-loop time, end-to-end simulation and archival time, archival time per state, archive size, compression ratio, sequential reconstruction time, and single-month reconstruction time. A separate 240-month memory benchmark measures all strategies using ten repetitions, recording peak and final resident-memory increases, retained rolling-array payload, explicitly buffered archive state, and archive size.

A focused 240-month benchmark compares pure delta encoding with checkpoint intervals of 3, 6, 12, 24, and 60~months, using ten repetitions per case. Single-month reconstruction targets month~239. The benchmark examines the trade-off between archive size and the cost of retrieving a late historical state.

Validation covers deterministic encoding and decoding, exact dynamic- and static-state reconstruction, snapshot and delta sequences, reopening archives, and sequential trajectory reconstruction. Final model-state digests and deterministic aggregate outputs are also compared during each benchmark repetition.

\subsection{Compact Numeric Representation}
Experiment~4 compares two compact representations with the rolling-history control. The control primarily stores identifiers as \texttt{int64} and numerical state as \texttt{float64}. The \texttt{compact\_integer} variant narrows integer metadata while retaining floating-point precision. The \texttt{mixed\_precision} variant additionally stores selected numerical fields as \texttt{float32}.

A dtype and value-range audit covers static state and all dynamic states from month~0 through month~240. Integer selection considers required ranges, sentinel values, and intended scalability. Floating-point selection considers representable range and trajectory-level sensitivity to reduced precision.

The compact-integer policy is summarised in Table~\ref{tab:int_policy}.
\begin{table}[htbp]
\centering
\small
\setlength{\tabcolsep}{4pt}
\caption{Integer representation policy.}
\label{tab:int_policy}
\begin{tabularx}{\textwidth}{Lll}
\toprule
\textbf{Fields} & \textbf{Control type} & \textbf{Compact type} \\
\midrule
Firm capital-input delays & \texttt{int64} & \texttt{int8} \\
Firm, household, and individual identifiers & \texttt{int64} & \texttt{int32} \\
Individual-to-firm and individual-to-household mappings & \texttt{int64} & \texttt{int32} \\
Individual activity status & \texttt{int8} & \texttt{int8} \\
\bottomrule
\end{tabularx}
\end{table}

Although observed identifiers would fit within \texttt{int16}, \texttt{int32} preserves capacity for larger populations and negative sentinel values while halving element payload relative to \texttt{int64}. Explicit range checks guard against integer overflow.

The mixed-precision variant extends this policy with the floating-point assignments in Table~\ref{tab:float32_fields}.
\begin{table}[htbp]
\centering
\small
\setlength{\tabcolsep}{4pt}
\caption{Fields selected for reduced-precision storage.}
\label{tab:float32_fields}
\begin{tabularx}{\textwidth}{lL}
\toprule
\textbf{Population} & \textbf{Fields stored as \texttt{float32}} \\
\midrule
Firms & Capital purchases, capital stock, used capital, wage markup \\
Households & Income, consumption, target consumption, saving rates, consumption weights \\
Individuals & Employee income, reservation wage \\
\bottomrule
\end{tabularx}
\end{table}

The firm fields \texttt{desired\_labour\_inputs} and \texttt{labour\_inputs} remain \texttt{float64} following the range audit. The dtype policy applies during initialisation and whenever values are appended, preventing newly generated arrays from reverting to the original storage type.

Floating-point storage checks reject non-floating inputs, non-finite values, out-of-range values, and conversions that turn a non-zero value into zero through underflow. Intermediate NumPy calculations may still use higher precision before results are converted to the selected storage type.

All three variants use the common population and parameter settings for 240~months with random seed~42. Each is measured ten times in a fresh process, with execution order cycled through all six implementation permutations. Process memory is sampled every 0.001~seconds.

Integer compaction is validated for exact trajectory preservation. Mixed precision is evaluated for each dynamic field throughout the complete 240-month trajectory using \texttt{numpy.allclose} with a relative tolerance of $10^{-5}$ and an absolute tolerance of $10^{-3}$. Relative $L_2$ error is calculated as the Euclidean norm of the difference between candidate and control arrays divided by the norm of the control array. If the control norm is zero, the error is recorded as zero when both arrays agree and infinity otherwise. Runtime, retained payload, process memory, and numerical accuracy are evaluated separately.

\section{Results}
\subsection{Selective Historical Access}
Capital-stock arrays agreed after each tested simulation month, and final aggregate outputs were identical between the baseline and selective-access implementations. Selective access therefore preserved the tested model behaviour.

Table~\ref{tab:exp1_runtime} compares simulation runtimes. The shortest scenarios showed small absolute differences, with selective access slightly slower at 12~months and slightly faster at 24~months. Larger median reductions appeared from 60~months onwards, reaching 21.30\% at 120~months and 18.94\% at 240~months.
\begin{table}[htbp]
\centering
\small
\setlength{\tabcolsep}{4pt}
\caption{Median runtime of baseline and selective historical access by simulation duration.}
\label{tab:exp1_runtime}
\begin{tabularx}{\textwidth}{rRRRR}
\toprule
\textbf{Months} & \textbf{Baseline median (s)} & \textbf{Selective median (s)} & \textbf{Runtime reduction} & \textbf{Speedup} \\
\midrule
12 & 0.019163 & 0.020218 & $-5.51\%$ & $0.948\times$ \\
24 & 0.050345 & 0.048681 & $3.30\%$ & $1.034\times$ \\
60 & 0.225763 & 0.192976 & $14.52\%$ & $1.170\times$ \\
120 & 0.752540 & 0.592255 & $21.30\%$ & $1.271\times$ \\
240 & 2.848259 & 2.308835 & $18.94\%$ & $1.234\times$ \\
\bottomrule
\end{tabularx}
\end{table}

Retained history payload was identical between implementations because both preserved complete histories. Sampled peak process-memory increases differed only slightly and without a consistent pattern across durations (Table~\ref{tab:exp1_memory}). At 240~months, selective access reduced the median sampled peak increase by approximately 3.00~MiB while both implementations retained 122.27~MiB of historical arrays.
\begin{table}[htbp]
\centering
\small
\setlength{\tabcolsep}{4pt}
\caption{Peak process-memory increase and retained NumPy-array payload.}
\label{tab:exp1_memory}
\begin{tabularx}{\textwidth}{rRRRR}
\toprule
\textbf{Months} & \textbf{Baseline peak (MiB)} & \textbf{Selective peak (MiB)} & \textbf{Difference (MiB)} & \textbf{Retained arrays (MiB)} \\
\midrule
12 & 7.64 & 7.44 & 0.21 & 6.60 \\
24 & 14.79 & 14.04 & 0.76 & 12.68 \\
60 & 37.16 & 37.42 & $-0.26$ & 30.95 \\
120 & 77.91 & 77.14 & 0.77 & 61.39 \\
240 & 157.37 & 154.37 & 3.00 & 122.27 \\
\bottomrule
\end{tabularx}
\end{table}

The shape-based estimates show a much larger difference in historical payload handled by the targeted operation (Table~\ref{tab:exp1_materialisation}). At 240~months, the baseline cumulatively materialised 1,103.21~MiB, whereas selective access logically required 9.11~MiB. The latter is 99.17\% lower than the baseline materialised payload.
\begin{table}[htbp]
\centering
\small
\setlength{\tabcolsep}{4pt}
\caption{Cumulative baseline materialised payload versus selective required payload.}
\label{tab:exp1_materialisation}
\begin{tabularx}{\textwidth}{rRRRR}
\toprule
\textbf{Months} & \textbf{Baseline materialised (MiB)} & \textbf{Selective required (MiB)} & \textbf{Avoided (MiB)} & \textbf{Baseline amplification} \\
\midrule
12 & 2.98 & 0.41 & 2.56 & $7.22\times$ \\
24 & 11.44 & 0.87 & 10.57 & $13.16\times$ \\
60 & 69.81 & 2.24 & 67.57 & $31.12\times$ \\
120 & 276.95 & 4.53 & 272.42 & $61.11\times$ \\
240 & 1,103.21 & 9.11 & 1,094.10 & $121.11\times$ \\
\bottomrule
\end{tabularx}
\end{table}

Repeated reconstruction of the growing historical array produces approximately quadratic growth in cumulative materialised payload. Selective access requires only the delayed industry columns, giving approximately linear cumulative growth under the tested configuration. These estimates explain the avoided historical processing but do not measure physical memory traffic.

The process-memory results provide limited evidence of lower peak resident memory. Sampling may miss short-lived allocations, and allocator reuse and page commitment can affect the observed peaks. The principal demonstrated benefits are reduced logical historical processing and lower median runtime in longer simulations.

\subsection{Bounded Rolling History}
Deterministic output summaries agreed across baseline, selective-history, and rolling-history implementations. Month-by-month validation also confirmed agreement within the specified tolerances, including correspondence between retained rolling windows and the trailing portions of baseline histories.

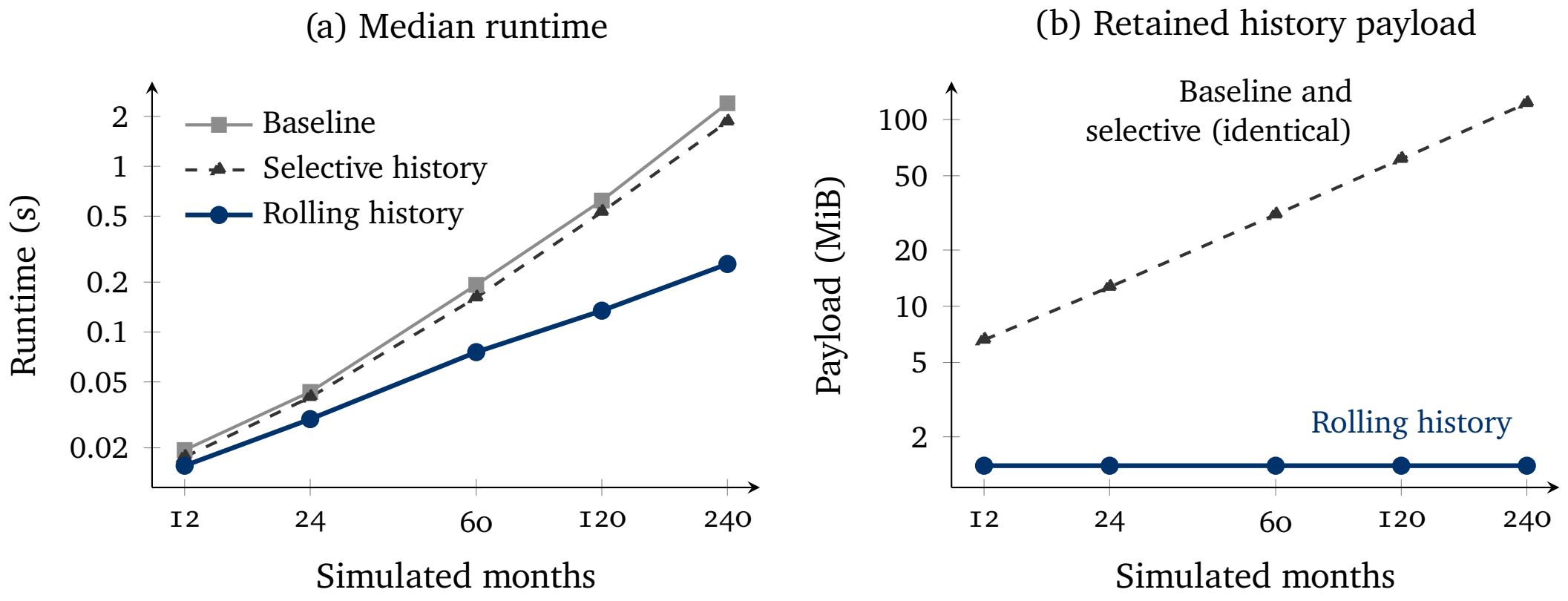
\begin{figure}[htbp]
\centering
\begin{tikzpicture}
\begin{axis}[width=0.5\linewidth,height=5.2cm,xmode=log,ymode=log,log ticks with fixed point,log basis x=10,   xtick={12,24,60,120,240},xticklabels={12,24,60,120,240},   xlabel={Simulated months},tick label style={font=\scriptsize},label style={font=\footnotesize},   title style={font=\footnotesize,align=left},legend style={font=\scriptsize,draw=none,fill=none},   legend cell align=left,axis lines=left,enlargelimits=0.06,clip=false,title={(a) Median runtime},ylabel={Runtime (s)},ytick={0.02,0.05,0.1,0.2,0.5,1,2},
  legend pos=north west]
  \addplot[black!45,mark=square*,mark size=1.6pt,thick] coordinates {(12,0.0194)(24,0.0435)(60,0.1926)(120,0.6211)(240,2.4010)};
  \addlegendentry{Baseline}
  \addplot[black!80,dashed,mark=triangle*,mark size=1.9pt,thick] coordinates {(12,0.0176)(24,0.0404)(60,0.1612)(120,0.5300)(240,1.8575)};
  \addlegendentry{Selective history}
  \addplot[OxfordBlue,mark=*,mark size=1.7pt,very thick] coordinates {(12,0.0156)(24,0.0298)(60,0.0756)(120,0.1345)(240,0.2573)};
  \addlegendentry{Rolling history}
\end{axis}
\end{tikzpicture}\hfill
\begin{tikzpicture}
\begin{axis}[width=0.5\linewidth,height=5.2cm,xmode=log,ymode=log,log ticks with fixed point,log basis x=10,   xtick={12,24,60,120,240},xticklabels={12,24,60,120,240},   xlabel={Simulated months},tick label style={font=\scriptsize},label style={font=\footnotesize},   title style={font=\footnotesize,align=left},legend style={font=\scriptsize,draw=none,fill=none},   legend cell align=left,axis lines=left,enlargelimits=0.06,clip=false,title={(b) Retained history payload},ylabel={Payload (MiB)},ytick={1,2,5,10,20,50,100}]
  \addplot[black!80,dashed,mark=triangle*,mark size=1.9pt,thick] coordinates {(12,6.60)(24,12.68)(60,30.95)(120,61.39)(240,122.27)};
  \addplot[OxfordBlue,mark=*,mark size=1.7pt,very thick] coordinates {(12,1.40)(24,1.40)(60,1.40)(120,1.40)(240,1.40)};
  \node[font=\scriptsize,anchor=south east,align=right] at (axis cs:100,60) {Baseline and\\selective (identical)};
  \node[font=\scriptsize,text=OxfordBlue,anchor=south east] at (axis cs:240,1.6) {Rolling history};
\end{axis}
\end{tikzpicture}
\caption{Bounded rolling history (Experiment~2). (a)~Median runtime of ten repetitions by simulated duration; rolling history is $7.22\times$ faster than selective history at 240~months. (b)~Retained NumPy-array history payload; baseline and selective history retain identical payloads, while rolling history stays at 1.396~MiB. Both axes are logarithmic.}
\label{fig:exp2}
\end{figure}

Rolling history had the lowest median runtime at every tested duration (Figure~\ref{fig:exp2}a). Its advantage increased with simulation duration. At 240~months, runtime decreased from 1.8575~s for selective history to 0.2573~s for rolling history, corresponding to a $7.22\times$ speedup. Relative to the original baseline measured in this experiment, the reduction was approximately 89.3\%, or $9.33\times$. Baseline runtimes differ between Experiments~1 and~2 (2.85~s and 2.40~s at 240~months) because each experiment was measured in separate benchmark sessions; all comparisons are therefore made within an experiment.
Retained history payload increased with duration in the baseline and selective-history implementations but remained approximately 1.396~MiB for rolling history (Figure~\ref{fig:exp2}b). At 240~months, bounding retention reduced historical array payload by 98.86\%.

Process-memory measurements showed similarly large reductions. At 240~months, the median sampled peak increase fell from 157.05~MiB for selective history to 4.00~MiB for rolling history, a reduction of approximately 97.45\%. Final process-memory increases were 124.76~MiB for the baseline, 124.71~MiB for selective history, and 3.77~MiB for rolling history.

Complete histories accumulate arrays with every timestep, whereas rolling histories stop growing once their retention windows are filled. Bounding those histories also limits the data available to subsequent history conversions and calculations. The runtime improvement therefore accompanies reductions in both retained storage and historical processing. These timings exclude archival of the discarded periods, which is evaluated separately in Experiment~3.

\subsection{Incremental Archival}
All accepted archival cases produced identical final-state digests for the same configuration and duration. Dynamic and static archived state could be reconstructed exactly.

Table~\ref{tab:exp3_strategies} compares dynamic archive size, median end-to-end runtime, and archival runtime overhead for the 240-month scenario. Raw snapshots had the lowest archival overhead, increasing median end-to-end time from 0.277~s without archival to 1.679~s. Independent compression reduced dynamic archive size by 11.87\% but increased runtime to 8.696~s.

Compressed XOR deltas produced the smallest dynamic archive at 102.534~MiB, a 16.14\% reduction relative to raw snapshots. Their additional saving over independently compressed snapshots was 4.85\%, while end-to-end runtime increased to 13.448~s.
\begin{table}[htbp]
\centering
\small
\setlength{\tabcolsep}{4pt}
\caption{Median end-to-end runtime and archival overhead by strategy.}
\label{tab:exp3_strategies}
\begin{tabularx}{\textwidth}{lRRR}
\toprule
\textbf{Strategy} & \textbf{Dynamic archive (MiB)} & \textbf{Median end-to-end time (s)} & \textbf{Runtime overhead vs no archive (s)} \\
\midrule
No archive & --- & 0.277 & 0.000 \\
Raw snapshots & 122.272 & 1.679 & 1.401 \\
Compressed snapshots & 107.759 & 8.696 & 8.419 \\
Compressed XOR deltas & 102.534 & 13.448 & 13.171 \\
Checkpointed XOR deltas & 102.969 & 13.360 & 13.082 \\
\bottomrule
\end{tabularx}
\end{table}

All implementations retained the same 1.396~MiB of active rolling-history arrays. Each archival strategy additionally preserved 241~states externally. Delta strategies additionally retained one preceding raw snapshot of 0.507~MiB. Raw and independently compressed snapshots required no retained previous-state buffer, although encoding and compression still used temporary memory.

Median sampled peak process-memory increases were 3.879~MiB without archival, 5.920~MiB for raw snapshots, 6.809~MiB for compressed snapshots, 7.695~MiB for compressed XOR deltas, and 7.703~MiB for checkpointed deltas. The higher peaks may reflect temporary payloads, compression buffers, and allocator behaviour.

\begin{figure}[htbp]
\centering
\begin{tikzpicture}
\begin{axis}[width=0.62\linewidth,height=5.2cm,ymode=log,axis lines=left,log ticks with fixed point,ytick={0.05,0.1,0.2,0.5,1,2},
  xlabel={Archive size increase vs.\ pure deltas (\%)},ylabel={Access time for month 239 (s)},
  tick label style={font=\scriptsize},label style={font=\footnotesize},
  xmin=-0.12,xmax=1.95,ymin=0.025,ymax=2.6,clip=false,
  nodes near coords,point meta=explicit symbolic,
  every node near coord/.append style={font=\scriptsize,text=OxfordBlue,anchor=south west,xshift=1pt,yshift=1pt}]
  \addplot[OxfordBlue,mark=*,mark size=1.8pt,thick] coordinates {
    (0.000,1.690)[none] (0.085,0.5773)[60] (0.212,0.2570)[24] (0.424,0.1482)[12] (0.848,0.0675)[6] (1.697,0.0348)[3]};
\end{axis}
\end{tikzpicture}
\caption{Storage--access trade-off of checkpointed compressed XOR deltas in the 240-month benchmark. Each point is one checkpoint interval (labels in months; \emph{none} is pure delta encoding); access time is the median of ten reconstructions of month~239. Twelve-month checkpoints make access $11.41\times$ faster for 0.424\,\% more storage; three-month checkpoints, $48.53\times$ faster for 1.697\,\%. The access-time axis is logarithmic.}
\label{fig:exp3_checkpoints}
\end{figure}
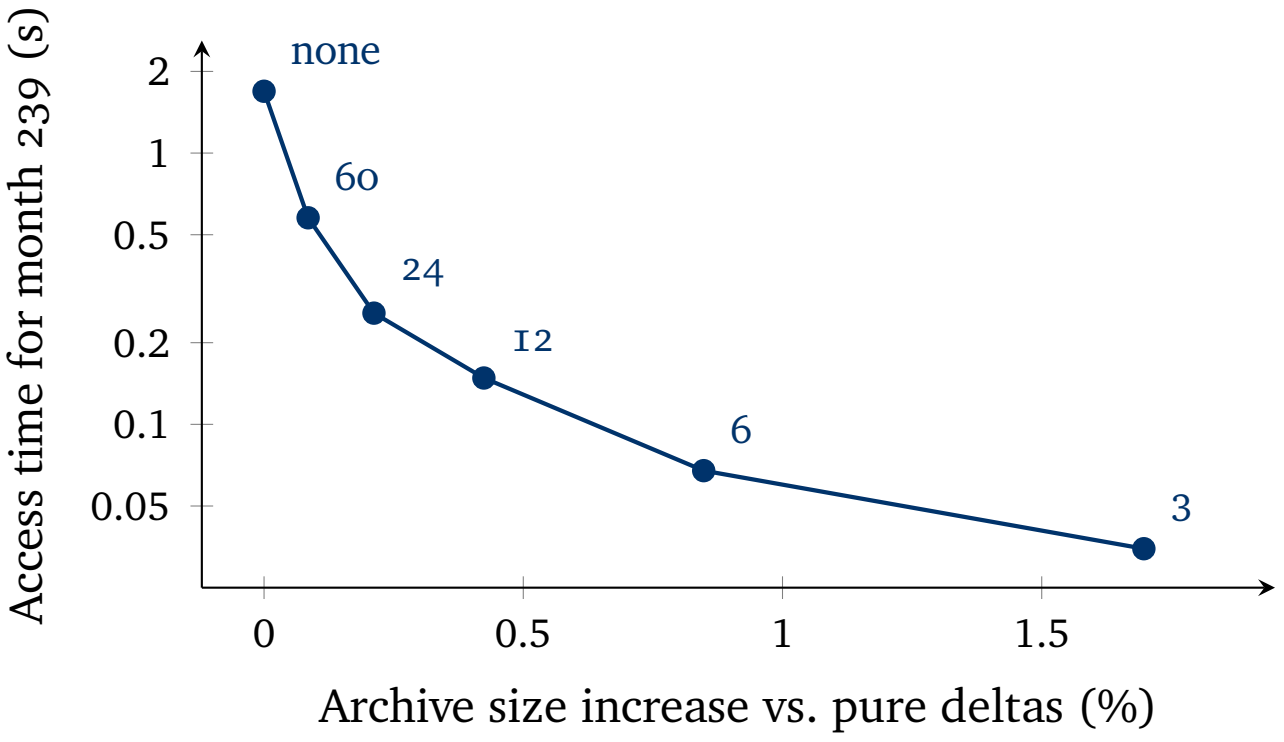

Periodic checkpoints substantially reduced the cost of accessing a late historical state. In the focused benchmark, reconstructing month~239 required a median of 1.690~s with pure deltas and 0.1482~s with 12-month checkpoints. The latter was $11.41\times$ faster while increasing dynamic archive size by 0.424\%, as shown in Figure~\ref{fig:exp3_checkpoints}.

More frequent checkpoints improved access at additional storage cost. A requested state can be reconstructed from its nearest preceding checkpoint instead of replaying the delta chain from month zero. Checkpoints did not provide the same benefit for full sequential reconstruction, which still processes every archived state.

\subsection{Compact Numeric Representation}
The range audit identified 11 floating-point fields suitable for testing with \texttt{float32} storage. Two firm fields, \texttt{desired\_labour\_inputs} and \texttt{labour\_inputs}, exceeded the finite range of \texttt{float32} during the audited trajectory. Trial conversions produced infinities, so both fields remained \texttt{float64}.

Integer compaction preserved the complete tested trajectory exactly. It reduced total counted retained array payload by 2.72\%, from 2.0334~MiB to 1.9780~MiB (Table~\ref{tab:exp4_memory}). Static payload decreased from 0.1299~MiB to 0.0745~MiB, but floating-point histories accounted for most retained data.

Mixed precision reduced total counted retained array payload by 48.59\%, to 1.0453~MiB. Working-history payload fell from 1.3962~MiB to 0.7210~MiB, and permanent initial-array payload fell from 0.5074~MiB to 0.2575~MiB.

Table~\ref{tab:exp4_memory} compares retained array payload and sampled peak process-memory increases across the three implementations. Retained payload includes active histories, permanent initial arrays, and static state. Payload reductions are calculated relative to rolling history, and the interquartile range (IQR) describes variability in the sampled peak increases.
\begin{table}[htbp]
\centering
\small
\setlength{\tabcolsep}{4pt}
\caption{Retained array payload and sampled peak process-memory increases by numeric representation.}
\label{tab:exp4_memory}
\begin{tabularx}{\textwidth}{lRRRR}
\toprule
\textbf{Implementation} & \textbf{Retained payload (MiB)} & \textbf{Reduction vs control} & \textbf{Median peak increase (MiB)} & \textbf{Peak IQR (MiB)} \\
\midrule
\texttt{rolling\_history} & 2.0334 & $0.00\%$ & 3.8574 & 0.3135 \\
\texttt{compact\_integer} & 1.9780 & $2.72\%$ & 3.9414 & 0.3750 \\
\texttt{mixed\_precision} & 1.0453 & $48.59\%$ & 2.5117 & 0.1514 \\
\bottomrule
\end{tabularx}
\end{table}

Mixed precision reduced the median sampled peak process-memory increase by 34.89\%. Its first-to-third-quartile interval was 2.421--2.572~MiB, compared with 3.761--4.074~MiB for rolling history. The small median increase under integer compaction occurred within overlapping quartile intervals and was not treated as an established regression.

All evaluated mixed-precision dynamic fields remained within the specified tolerances, and the validated implementation introduced no non-finite values. The maximum relative $L_2$ deviation across evaluated fields and months was approximately $5.41 \times 10^{-6}$. The largest absolute errors occurred in the two labour-input fields retained as \texttt{float64}, reflecting propagation from upstream state stored as \texttt{float32}.
\begin{table}[htbp]
\centering
\small
\setlength{\tabcolsep}{4pt}
\caption{Median runtime by numeric representation.}
\label{tab:exp4_runtime}
\begin{tabularx}{\textwidth}{lRRR}
\toprule
\textbf{Implementation} & \textbf{Median runtime (s)} & \textbf{IQR (s)} & \textbf{Change vs control} \\
\midrule
\texttt{rolling\_history} & 0.299165 & 0.077932 & $0.00\%$ \\
\texttt{compact\_integer} & 0.288241 & 0.053550 & $-3.65\%$ \\
\texttt{mixed\_precision} & 0.269257 & 0.137795 & $-10.00\%$ \\
\bottomrule
\end{tabularx}
\end{table}

Mixed precision had a 10.00\% lower median runtime than rolling history (Table~\ref{tab:exp4_runtime}). However, their quartile intervals overlapped substantially, spanning approximately 0.246--0.383~s and 0.266--0.344~s, respectively. The descriptive results therefore do not establish a consistent runtime improvement. Storage-time dtype conversions and validation may offset some benefits of smaller arrays.

The experiment demonstrates a substantial memory reduction for the selected representation within the tested trajectory, with numerical differences remaining within the chosen tolerances.

\section{Discussion}
\subsection{Combined Findings and Trade-Offs}
The four experiments addressed historical access, retention, archival, and numeric representation. The largest combined runtime and memory improvements in the prototype came from bounding the histories retained and processed during active computation. Selective access reduced unnecessary historical reconstruction, but complete histories continued to accumulate. Rolling histories addressed this remaining growth by matching retention to each field's temporal dependencies.

These findings support separating computational state from analytical output. Current calculations may require only recent values or selected delayed periods, while subsequent analysis may require the complete trajectory. Incremental archival accommodated both requirements by preserving historical output externally while keeping active histories bounded. This separation is particularly relevant to ABMs used repeatedly for calibration and sensitivity analysis, where improvements to individual runs can accumulate across a research workflow~\cite{Kang2022, Platt2020}.

Archival nevertheless introduces additional costs. Raw snapshots provided the lowest output overhead among the tested archival strategies. Independent compression reduced storage while preserving direct access to individual states. Compressed XOR deltas achieved further storage savings but increased archival runtime and reconstruction dependencies. Periodic checkpoints improved access to late historical states at a small storage cost. The appropriate representation therefore depends on storage constraints and whether historical access is predominantly sequential or directed at individual periods.

Compact numeric representations reduced the remaining memory footprint. Integer compaction preserved values exactly but had a limited overall effect because floating-point arrays dominated retained payload. Mixed precision produced a substantially larger memory reduction, with differences remaining within the selected tolerances over the tested trajectory. Runtime measurements did not establish a consistent speedup. Numeric compaction consequently requires field-specific assessment of range and precision, together with validation of propagated effects throughout the simulation.

Taken together, the experiments suggest a practical optimisation sequence:
\begin{enumerate}
\item access only the historical values required;
\item retain only the history needed for active computation;
\item archive older values outside the active model;
\item represent the remaining data using appropriately sized types.
\end{enumerate}

This sequence reflects the opportunities investigated here. Its ordering was not evaluated against alternative optimisation sequences, and the combined effect of all four strategies remains to be measured.

The results also demonstrate why memory optimisation requires several complementary metrics. Selective access reduced logical historical processing without reducing retained history. Rolling histories reduced active storage but removed direct access to older periods. Archival restored historical availability at additional runtime and storage cost, while mixed precision reduced memory with small numerical differences. Evaluating these changes together makes their benefits and trade-offs visible.

\subsection{Limitations and Future Work}
Using a standalone prototype rather than the complete INET Oxford macromodel allowed each strategy to be studied in isolation, under controlled conditions and without multi-country data dependencies. It is also the principal limitation: the prototype reproduces selected data structures and access patterns but simplifies economic behaviour and the configuration space. The measured improvements therefore demonstrate potential within the tested implementation. Their magnitude after production integration remains to be established.

Holding population sizes and other model parameters constant, and using one deterministic random seed, isolated the effect of simulation duration and made every run exactly comparable across strategies. At the same time, it limits how far the findings generalise. Further evaluation should vary agent populations, industries, countries, random seeds, and behavioural scenarios. Measurements on additional hardware would help establish how the findings depend on the execution environment. Hardware performance counters could also assess cache misses (e.g., L1 data cache and last-level cache miss counts such as \texttt{L1-dcache-load-misses} and \texttt{LLC-load-misses}), memory bandwidth (e.g., integrated memory-controller read/write byte counters), and physical data transfers (e.g., off-core DRAM cache-line requests) more directly than the logical-payload estimates used here.

Bounded retention depends on a complete account of temporal dependencies. Applying it to the INET Oxford macromodel requires a field-level dependency audit and regression testing. Subsequent model changes may introduce longer historical requirements, so retention policies must evolve with the calculations they support. The current implementation removes old entries from Python lists. A production version could evaluate ring buffers or \texttt{collections.deque} as alternative bounded-history structures.

Writing one binary file per simulation month keeps the archival implementation simple and makes each archived state directly accessible, but it introduces file-management overhead. Its dynamic-payload measurements also capture a different storage quantity from total filesystem usage, which includes metadata and allocation overhead. Production alternatives include appendable containers or resizable, chunked HDF5 datasets. The use of \texttt{zlib} provides a controlled comparison but does not establish the best compressor for economic simulation data. Compression and delta-encoding benefits may change with state similarity, numeric representation, and compression algorithm.

The archived fields support the evaluated historical reconstruction, but the archive was not validated as a complete restart system. Exact continuation of a production simulation may require additional state, including random-number generator state and other runtime information.

Mixed-precision findings are limited to the audited value ranges, selected tolerances, and tested trajectory. Other configurations may exceed those ranges or amplify rounding differences, particularly where behavioural rules contain thresholds or branching conditions. Further validation should assess these effects across additional seeds, scenarios, and simulation durations.

Finally, the four strategies should be integrated and evaluated together. Their individual improvements cannot simply be combined to predict end-to-end performance. Archival adds work to the rolling-history implementation, and compact representations may alter archive size, compression behaviour, and numerical outcomes. An integrated evaluation would establish the overall balance between runtime, active memory, historical availability, and accuracy.

Beyond Python-level container optimisations, these findings point toward deeper architectural integration between simulation semantics and hardware memory hierarchies. While rolling histories and external archival decouple active execution state from analytical output at the application layer, dynamic array reallocations and interpreter-mediated data movement still limit cache locality and concurrency at scale. Addressing this bottleneck motivates low-level, data-oriented runtime architectures (e.g., statically typed C++23 implementations) that enforce contiguous structure-of-arrays layouts and separate mutable active state from append-only, immutable historical memory regions \cite{Christen2027WCCS,Sung2012}. Such designs could allow analytical queries, incremental checkpointing, and parallel execution to operate concurrently with less synchronisation and copying, which remains to be demonstrated.

\section{Conclusion}
This study evaluated four memory-aware programming strategies in a standalone economic ABM prototype derived from the INET Oxford macromodel. The experiments examined selective historical access, bounded retention, incremental archival, and compact numeric representation.

The largest combined runtime and memory improvements came from bounding historical retention. At 240~months, retained history payload fell from 122.27~MiB to 1.396~MiB, a reduction of 98.86\%. Without archival, the rolling-history implementation achieved a $7.22\times$ speedup relative to selective access and $9.33\times$ relative to the original baseline. Incremental archival preserved complete historical output while maintaining bounded active histories, with additional costs depending on the storage strategy.

Relative to the rolling-history control, mixed precision reduced total counted retained array payload by 48.59\% and median sampled peak process-memory increase by 34.89\%. Numerical differences remained within the selected tolerances over the tested trajectory, although runtime measurements did not establish a consistent speedup.

The findings support matching historical access and retention to computational dependencies, separating active state from analytical output, and selecting numeric representations according to field requirements. The measured benefits apply to the simplified prototype. Integration into the complete INET Oxford macromodel, validation across broader scenarios, and evaluation of the combined strategies are needed to establish their production impact.

\section*{Artifact Availability}
The prototype implementation, validation suites, benchmark scripts, and raw and summarised results used in this study are openly available on GitHub at \url{https://github.com/SoheylaE99/Thesis_Prototype/tree/thesis-submission}.% v2: replace with https://github.com/christen-group/abm-memory-tofighi-2026 and the Zenodo concept DOI after the transfer and v1.0.0 release

\section*{Acknowledgments}
This article is based on Soheyla Tofighi's bachelor's thesis, ``Memory-Aware Programming for Large-Scale Agent-Based Economic Models''~\cite{Tofighi2026Thesis}, completed at the University of Applied Sciences and Arts Northwestern Switzerland (FHNW) under the supervision of Patrik Christen. During the preparation of this manuscript, the authors used a large language model (Google Gemini) for structural editing, LaTeX formatting, and language polishing. Anthropic Claude was additionally used to revise the manuscript for submission, including tightening claims, correcting references, and checking the reported values against the archived results, and to draft the repository documentation. Soheyla Tofighi used ChatGPT (OpenAI) to assist with code generation and debugging, with rephrasing her own written text, and with summarising and condensing her findings. The authors reviewed and edited all content and take full responsibility for the publication.

\printbibliography

\end{document}